# Asymptotic scaling of *Q*-factors near bound states in the continuum: A multipolar radiation perspective

Jiang Hu [1,2], Chaofan Zhang [1,2*], Wei Liu [1,2†]

[1]*College for Advanced Interdisciplinary Studies, National University of Defense Technology, Changsha 410073, People’s Republic of China*
[2]*Nanhu Laser Laboratory and Hunan Provincial Key Laboratory of Novel Nano-Optoelectronic Information Materials and Devices, National University of Defense Technology, Changsha 410073, People’s Republic of China*
[*]Contact author: c.zhang@nudt.edu.cn
†Contact author: wei.liu.pku@gmail.com

**Abstract**

In photonic crystal slabs, connections have been established between optical bound states in the continuum (BICs) and their unit-cell radiation zeros (singular V points), with the topological charges of BICs being equal to the Poincaré indexes of the V points [Phys. Rev. Lett. 122, 153907 (2019)]. Here we further extend this connection, revealing that the $Q$-factor asymptotics of Bloch modes close to BICs can be mapped to intensity asymptotics of unit-cell radiations close to V points. For BICs in both square and hexagonal photonic crystal slabs, we substantiate this connection, verifying that the unit-cell radiation intensities and inverse $Q$-factors ($1/Q$) of Bloch modes exhibit identical asymptotic scaling laws. From our multipolar radiation perspective, the information of asymptotic behaviors around BIC has already been encoded into the BIC itself, from which asymptotic properties can be directly extracted without calculating neighboring Bloch modes. Our work has revealed a hidden dimension of BICs and provided a more efficient approach to obtain their asymptotic properties, which could be of great significance to accelerate the inverse designs of various BIC-based photonic devices.

## I. Introduction

Bound states in the continuum (BICs) are localized eigenstates embedded in a continuum of propagating unbounded waves, with robust (*e.g.* symmetry-protected) or accidental vanishing couplings to open channels [1,2]. In photonic crystal slabs, symmetries or destructive interferences can eliminate all out-of-plane radiations and isolate, from continuum, Bloch modes even above the light line to form BICs [3,4]. A shift from the ideal parameters (*e.g.* perturbations that break the protecting symmetry) can restore weak couplings to free space, making the ideal BICs accessible to a wide range of realistic applications [5,6]. In particular, the high $Q$-factors and thus near-field enhancements associated with BICs can be exploited to lower the lasing threshold [7–9] and to enhance nonlinear harmonic generations in various photonic structures [10–13]. The long lifetimes of these high-$Q$ resonances also provide a route to realize strong exciton–photon coupling and polariton Bose–Einstein condensation in photonic-crystal structures [14]. In the momentum space, the BIC can be characterized by its topological charge that depends on the windings of the polarization line fields around it [2,15,16]. Different topological charges can be obtained through tuning the optical and geometric parameters of the slabs [17–22], and can be exploited to generate structured waves [23–26], including chiral, unidirectional, and/or arbitrarily-polarized radiations [27–29].

In recent years, beyond its topological charge, the asymptotic scaling of the radiative $Q$-factors of Bloch modes near a BIC has become another major concern [30-34]. For a neighboring Bloch mode with a tiny wave-vector displacement $\Delta k$ from a BIC, the leading power with which inverse $Q$-factors ($1/Q$) grows indicates how rapidly radiative loss increases and hence determines the momentum-space range over which high-$Q$ operation can be sustained [35,36]. Moreover, the asymptotics around BICs decide loss contrast between competing fundamental and higher-order modes in large-area cavities, which are vitally important for many practical lasing applications [37–39]. This asymptotic behavior is tunable rather than being universally fixed: *e.g.* merging BICs can change the scaling law of $1/Q$ from quadratic to other orders and consequently suppress disorder-induced radiations [30–34]. Conventionally, to obtain the asymptotic properties requires calculating numerous neighboring Bloch modes [40–42], and similarly to determine the topological charge of a BIC generally involves sampling the far-field polarization fields of many neighboring modes on a closed momentum-sphere loop around the BIC [15,43–46]. Our previous work shows that the topological charge can be extracted directly from the BIC itself, without involving any other nearby modes [16,47]: the topological charge is equivalent to the Poincaré index of the corresponding V point of the unit-cell radiations at the BIC. Now there is a natural question to ask: can the asymptotic properties of Bloch modes around a BIC can be, following a similar approach, extracted directly from the BIC itself?

Here we show that the $Q$-factor asymptotics around BICs can indeed be obtained without calculating other Bloch modes in the proximity. We reveal that scaling laws for i$1/Q$ are identical to those for intensities around the corresponding V points of unit-cell radiations at BICs**.** Starting from the BIC eigen-fields (near fields), we reconstruct its unit-cell radiation pattern through multipolar expansions and evaluate the radiation intensity asymptotics around the V point. At the same time, we solve for the complex eigenfrequencies of neighboring Bloch modes and evaluate the asymptotic properties of $Q$-factors. For BICs in both square and hexagonal photonic crystal slabs, we verify that the radiation intensities and $1/Q$ exhibit identical asymptotic scaling laws. From our multipolar radiation perspective, the BIC eigenfield suffices to determine the full asymptotic properties of neighboring Bloch modes. Our work renders a more efficient technique of asymptotic analysis for photonic structures, which might accelerate the inverse designs of various BIC-based photonic devices.

## II. Intensity asymptotics around V points of Multipolar Radiations

We start from multipolar radiations and its isolated radiation zeros (V points). Two parameters can be employed to characterize a V point: the Poincaré index $q$ decided by the transverse far polarization fields around it [16,48] and an asymptotic scaling parameter s that characterizes how the radiation intensity decreases asymptotically when approaching the V point in the momentum space:

$$I_{\mathrm{rad}} \propto |E|^2 \propto \alpha(\Delta k)^s. \tag{1}$$

Here $E$ is the electric field amplitude and $\Delta k = |\Delta \boldsymbol{k}| = |\boldsymbol{k}_{\mathrm{rad}}\text{-}\boldsymbol{k}_{\mathrm{bic}}|$ is the momentum-space displacement between the V point and a radiation direction in its close proximity; $\alpha$ is the proportionality factor and $s$ is the scaling parameter. At the V point, $I_{\mathrm{rad}}$ is at its global minimum ($I_{\mathrm{rad}} = 0$), and a smooth radiation pattern ensures that $s$ is an even integer, which could be different for different orientations of $\Delta \boldsymbol{k}$ [49]: that is, s could be different when $\boldsymbol{k}_{\mathrm{rad}}$ approaches $\boldsymbol{k}_{\mathrm{bic}}$ along different directions. Generally speaking, the global minimum is more stable when $s$ is isotropic (independent of the orientation of $|\Delta \boldsymbol{k}|$) and the most stable generic scenario is that $s$ is isotropically equal to 2 [$I_{\mathrm{rad}} \propto (\Delta k)^2$], which corresponds to a nondegenerate critical Morse point [49]. As a result, for most physical charge-current distributions, we would have an isotropic s parameter around V point and without the presence of extra symmetry, generically $s = 2$. We emphasize that the isotropy of $s$ does not mean that the radiation intensity distribution is isotropic, since the proportionality factor $\alpha$ is generally anisotropic.

In Figs. 1(a) and (b) we present the dipole and quadrupole (either electric or magnetic ones) radiation patterns, where the V points are marked, with the corresponding Poincaré indexes and radiation intensity asymptotics also shown. It is clear that all the V points are nondegenerate critical points with $q = \pm 1$ and isotropic $s = 2$. We proceed to show the results for an octupole [Figs. 1(c)] and an Kerker dipole [Fig. 1(d); a pair of overlapped orthogonal electric and magnetic dipoles with equal amplitude and phase] [50], where nondegenerate critical points emerge with $q = \pm 2$ and isotropic $s = 4$. We emphasize that the correspondence $s = 2|q|$ is observed, which agrees with the relation already revealed in previous works of BICs [30–34,39].

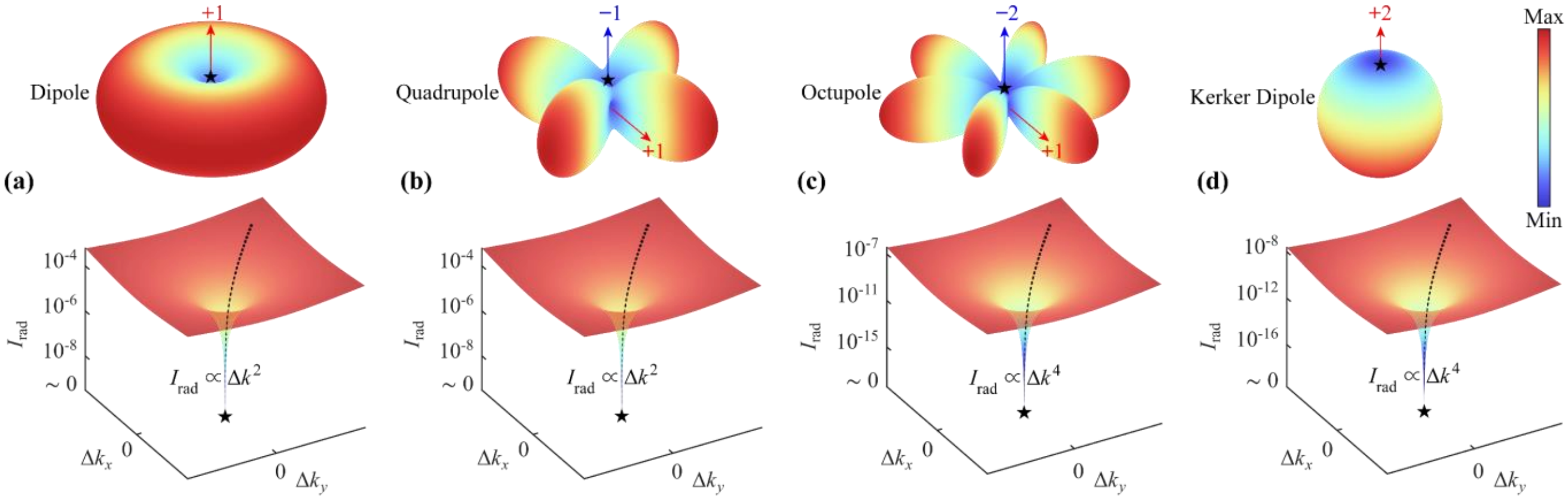

**FIG. 1.** Radiation patterns and local intensity asymptotics around singular V points of four ideal sources: (a) dipole, (b) quadrupole, (c) octupole, and (d) Kerker dipole. In the upper panels, arrows mark directions of selected V points with their Poincaré indices also specified. Black stars identify the V points chosen for detailed asymptotic analysis. The lower panels show the normalized radiation intensity $I_{\text{rad}}$ as a function of wavevector displacement on a logarithmic intensity scale. For each source, the intensity is normalized to the maximum of the corresponding full radiation pattern. All V points of dipole and quadrupole exhibit quadratic scaling ($s = 2$ for both $q = \pm 1$), whereas V points with $q = \pm 2$ for octupole and Kerker dipole exhibit quartic scaling ($s = 4$).

## III. Connecting intensity asymptotics around V points of unit-cell radiations to *Q*-factor asymptotics around BICs

### A. From unit-cell radiation of BIC to its neighboring Bloch modes

For photonic crystal slabs, it was previously revealed that the formation of BICs originations from the overlapping of V points of unit-cell radiations with the open diffraction channels [16,51]. Moreover, it has been discovered that the topological charge of the BIC is equivalent to the Poincaré index of the corresponding V point [16]. The underlying mechanism this equivalence is: the radiation polarizations of the neighboring Bloch modes are asymptotically identical to the polarizations of unit-cell radiations around the V point [16]. Following the same mechanism, the radiation losses of the neighboring Bloch modes around BIC are asymptotically proportional to the intensity of the unit-cell radiations around the V point:

$$P_{\text{rad}} \propto I_{\text{rad}} \propto \alpha(\Delta k)^s. \tag{2}$$

According to the definition, the inverse radiation $Q$-factors (without considering the intrinsic losses) can be expressed as $1/Q_{\text{rad}} = P_{\text{rad}}/(\omega U)$, where $\omega$ and $U$ are respectively the angular frequency and energy of the corresponding Bloch mode. For a BIC, $P_{\text{rad}} = 0$ and $\omega U$ is a finite positive quantity and thus $Q_{\text{rad}} = \infty$. For a Bloch mode in the close proximity of BIC, the asymptotic behavior of $1/Q_{\text{rad}}$ is decided by that of $P_{\text{rad}}$ alone, and according to Eqs. (2) we have:

$$1/Q_{\text{rad}} \propto P_{\text{rad}} \propto \alpha(\Delta k)^s. \tag{3}$$

In previous studies for the $Q$-factor evolutions around BICs, the complex eigenfrequency $\widetilde{\omega}$ of the Bloch mode is obtained numerically through COMSOL. The $Q$-factor can then be obtained through $Q = \text{Re}(\widetilde{\omega})/[2|\text{Im}(\widetilde{\omega})|]$ and for lossless structures we have $Q_{\text{rad}} = Q$ [16,48–53] Equation (3) renders an alternative approach to analyze the $Q$-factor asymptotics: (i) calculate the corresponding eigen-fields (near fields) of the BIC through COMSOL; (ii) extract the electric and magnetic multipole coefficients from the polarization current in one unit cell; (iii) calculate the corresponding far-field radiations of the unit-cell, which includes radiation intensity information $I_{\text{rad}}$ on the whole momentum sphere.

In the following two subsections (Sections III. B and C), we aim to verify the aforementioned correspondence between asymptotics of $Q$-factors and unit-cell radiations in Eq. (3) through specific photonic crystal slabs. We employ two air-suspended, lossless, and nondispersive dielectric slabs with different lattice symmetries [see insets of Fig. 2(a) and Fig. 4(a)]. Both slabs have a refractive index of $n = 3.55$, a lattice constant of $a = 500$ nm, and a thickness of $t = 0.34a$ (170 nm). The square lattice contains circular air holes of diameter $d_1 = 0.55a$ (275 nm); the hexagonal slab contains a triangular array of circular holes with $d_2 = 0.51a$ (255 nm). The band diagrams use the normalized frequency $\omega a/(2\pi c)$ and the in-plane wave is normalized by units of $2\pi/a$.

## B. Asymptotics for BICs in square-lattice photonic crystal slabs

The square-lattice slab provides the first test of the correspondence established in Eq. (3). As shown in Fig. 2(a), BICs A and B lie on the TM-like band at $\Gamma$ and along $\Gamma$–M (off-$\Gamma$ point, $-0.0698k$), respectively, and both carry $q = +1$; BIC C lies on the TE-like band at $\Gamma$ and carries $q = -1$. Figures 2(b)–2(d) show $1/Q_{\mathrm{rad}}$ distribution extracted directly from the complex eigenfrequencies of neighboring Bloch modes around those three BICs. Each $1/Q$ distribution has an isolated zero at the BIC ($Q_{\mathrm{rad}} = \infty$) and manifest a quadratical scaling law: $1/Q_{\mathrm{rad}} \propto (\Delta k)^2$. The three BICs therefore all have $s = 2$, independent of the sign of the topological charge: the sign determines the sense of polarization field winding, which has nothing to do with the radial scaling law. The off-$\Gamma$ location of B (accidental BIC) does not change the generic quadratic scaling, but results in an elongated anisotropic landscape due to the lack of geometric symmetry at $\Gamma$ point. this elongated distribution originates from the anisotropy of $\alpha$ in Eq. (3) since even for accidental BIC B s is fixed at $s = 2$. In contrast, for BICs A and C, both $\alpha$ and $s$ is isotropic. In Figs 2(b)-(d) we include a contour line for each BIC (white dashed line), further visualizing the anisotropy (isotropy) of $\alpha$ for BIC B (BICs A and C).

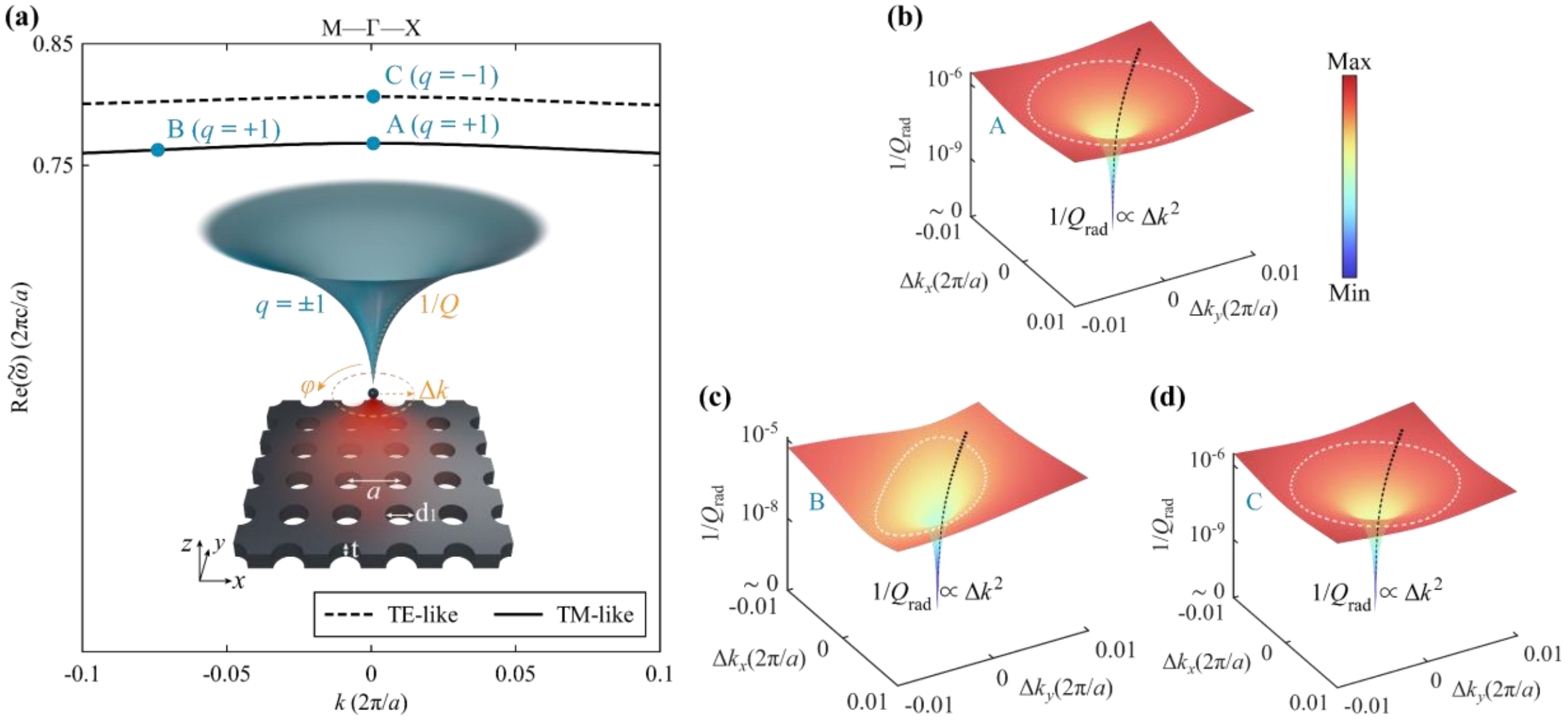

**FIG. 2.** Band structure and $Q$-factor asymptotics around BICs in the square-lattice slab. (a) BICs A ($q = +1$) and B ($q = +1$) lie on the solid TM-like band at $\Gamma$ and along $\Gamma$–M (off-$\Gamma$ point, $-0.0698k$), respectively; BIC C ($q = -1$) lies on the dashed TE-like band at $\Gamma$. The inset illustrates the slab geometry and the radiation-loss distribution near a unit-charge ($|q| = 1$) BIC. (b)–(d) $1/Q_{\mathrm{rad}}$ distributions around BICs A, B, and C, respectively, extracted from complex Bloch eigenfrequencies. Each zero is characterized by a quadratic asymptotic scaling of $s = 2$. Black dotted lines mark selected radial cuts and white dashed contour line for each BIC further visualizing the anisotropy (isotropy) of $\alpha$. Local horizontal axes span $\pm 0.01$ in units of $2\pi/a$, and vertical scales are panel specific. The finite-displacement anisotropy visible for B does not change its isotropic quadratic asymptotic behavior.

The connection we reveal in Eq.(3) provides alternative route to obtain the asymptotic behaviors around BICs, without calculating the complex eigenfrequencies of neighboring Bloch modes as implemented in Fig. 2. Figure 3 presents the distributions of unit-cell radiation intensity $I_{\mathrm{rad}}$, calculated through by multipole expansions of the eigenfields associated with each BIC [16,47,50,51]. The upper panels show the intensity distributions around the corresponding V points for the three BICs discussed in Fig. 2, and the lower panels show more details of the asymptotic distributions on arbitrary ($s$ is isotropic) planes of cross sections (insets show the unit-cell radiations on the whole momentum sphere). For all BICs A, B, and C, the asymptotic scaling law is $I_{\text{rad}} \propto (\Delta k)^2$ with $s = 2$, being consistent with those shown in Fig. 2, as predicted by Eq. (3).

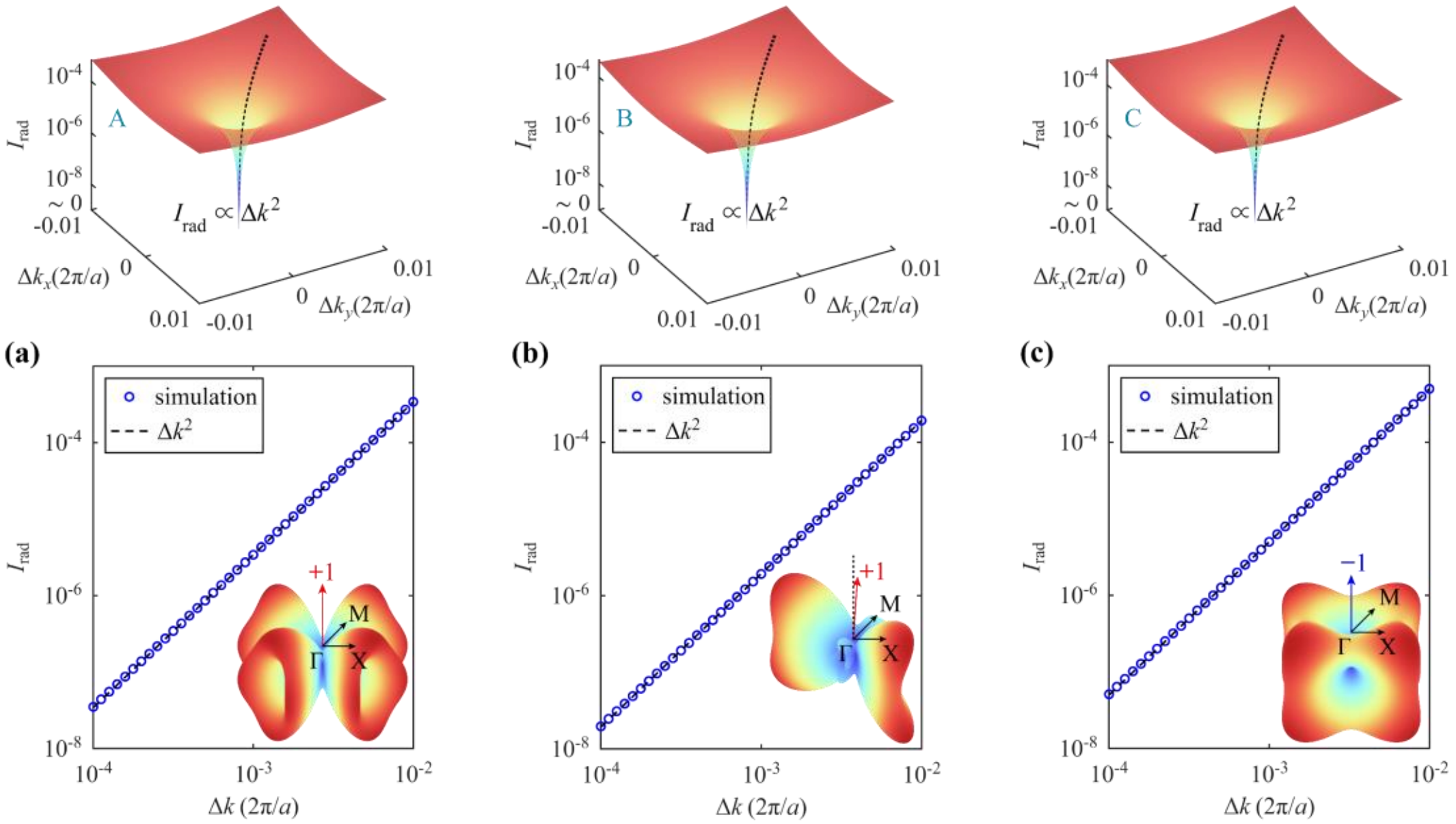

**FIG. 3. (a)-(c)** Asymptotic analysis based on unit-cell radiations for BICs A-C in the square-lattice photonic crystal slab studied in Fig. 2. Upper panels show the normalized $I_{\text{rad}}$ distributions around the corresponding V points. Lower panels show the asymptotic details on arbitrary cross sections: blue open circles are numerical results, and black dashed lines are lines of quadratic fitting. Insets of the lower panels show the full unit-cell radiations on the momentum sphere, with the corresponding V points and their Poincaré indices specified. For off-Γ BIC B in (b), the arrow marks the oblique direction of V point (polar angle is 3.82°), and the vertical dotted line denotes the slab normal. For all three BICs $s = 2$, being consistent with the asymptotic behavior independently calculated from complex eigenfrequencies of Bloch modes, shown in Figs. 2(b)–2(d).

### C. Asymptotics for BICs in hexagonal-lattice photonic crystal slabs

The hexagonal-lattice slab provides a further test of the correspondence established in Eq. (3), now including higher-order ($|q| > 1$) BICs. As shown in Fig. 4(a), BICs D and E lie on the same TM-like band at Γ point and along Γ–K (off-Γ point, $0.1007k$), with $q = -2$ and $q = -1$ respectively; BIC F lies on the TE-like band at Γ with $q = -2$. Figures 4(b)–4(d) show the $1/Q_{\text{rad}}$ distributions extracted directly from the complex eigenfrequencies of neighboring Bloch modes. Each distribution has an isolated zero at the corresponding BIC, where $Q_{\text{rad}} = \infty$. BICs D and F exhibit quartic scaling, $1/Q_{\text{rad}} \propto (\Delta k)^4$, whereas E exhibits quadratic scaling, $1/Q_{\text{rad}} \propto (\Delta k)^2$; that is, $s = 4$ for D and F and $s = 2$ for E. Similar to the square-lattice slab, the sign of $q$ determines the sense of polarization-field winding rather than the radial power law: s is independent of the sign of $q$. In Figs 4(b)-(d) we also include a contour line for each BIC (white dashed line), further visualizing the anisotropy (isotropy) of $\alpha$ for BIC E (BICs D and F). For BIC E, its off-Γ location results in an anisotropic $Q$-factor distribution, similar to BIC B in Fig. 2. In contrast to the square-lattice slab, here we obtain higher-order BICs with non-quadratic quartic scaling ($s = 4$), which originates from the higher-order rotational symmetry of the lattice, and the thus induced non-generic V point ($q = -2$) as will be shown in Fig. 5.

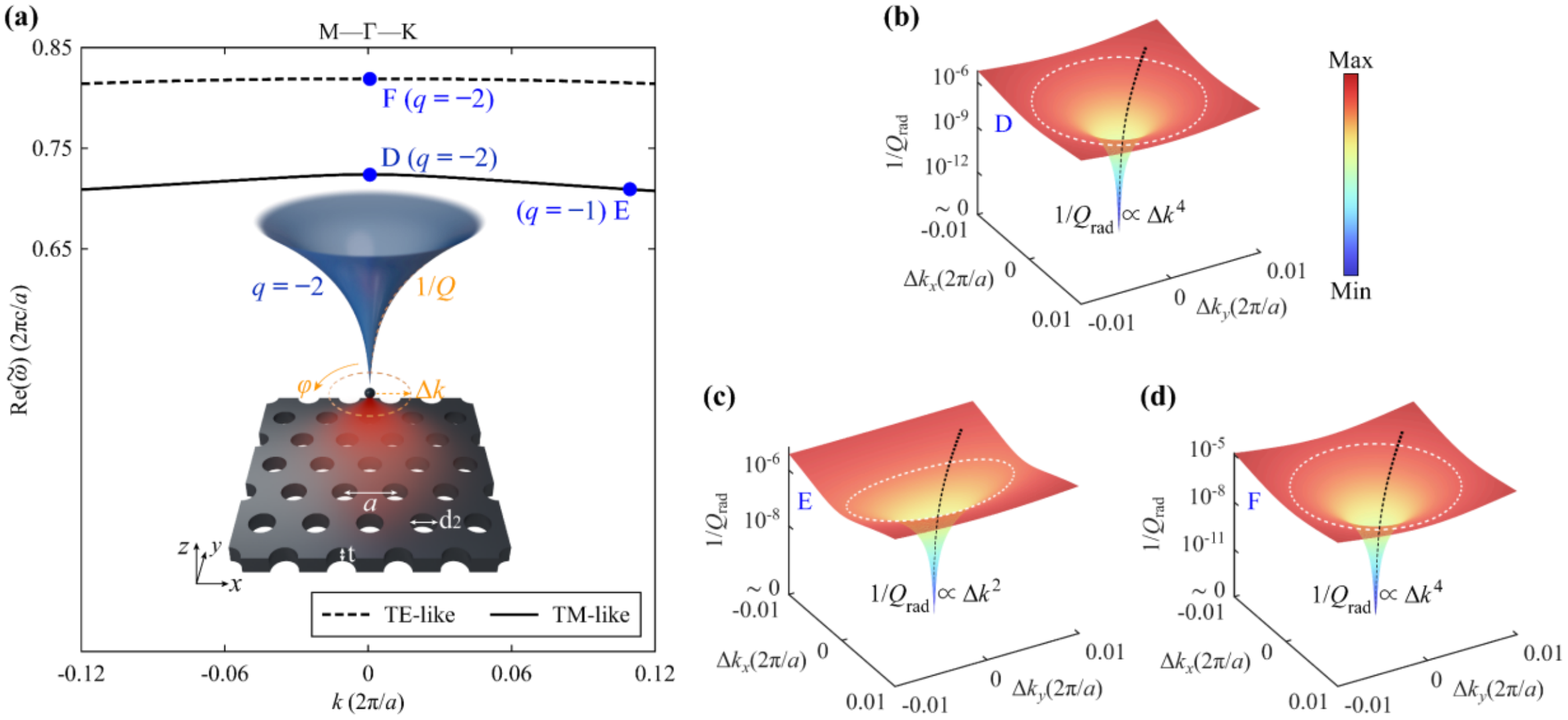

**FIG. 4.** Band structure and radiative-loss asymptotics of BICs in the hexagonal-lattice slab. (a) D ($q = -2$) and E ($q = -1$) lie on the solid TM-like band at Γ and along Γ–K (off-Γ point, $0.1007k$), respectively; F ($q = -2$) lies on the dashed TE-like band at Γ. The inset illustrates the slab geometry and the radiation-loss funnel near a charge −2 BIC. (b)–(d) $1/Q_{\text{rad}}$ distributions near D, E, and F, respectively, extracted from complex Bloch eigenfrequencies. Each distribution has an isolated zero at the BIC. D and F exhibit quartic scaling with $s = 4$, whereas E exhibits quadratic scaling with $s = 2$. Black dotted lines mark selected radial cuts and white dashed contour line for each BIC further visualizing the anisotropy (isotropy) of $\alpha$. Local horizontal axes span $\pm 0.01$ in units of $2\pi/a$, and vertical scales are panel specific. The finite-displacement anisotropy visible for E does not change its isotropic quadratic asymptotic behavior.

Figure 5 further presents the normalized unit-cell radiation intensity $I_{\text{rad}}$ obtained by multipolar expansions of each corresponding BIC eigenfield. The upper panels show the intensity distributions around the corresponding V points, and the lower panels show the asymptotic behavior on arbitrary cross-sectional planes, with insets displaying the unit-cell radiations on the whole momentum sphere. BICs D and F manifest $I_{\text{rad}} \propto (\Delta k)^4$ with $s = 4$, whereas E exhibits $I_{\text{rad}} \propto (\Delta k)^2$ with $s = 2$, which agree with the scaling factors obtained through the complex eigenfrequency technique as shown in Fig. 4. We emphasize that for all off-Γ BICs, due to the absence of geometric symmetry, the corresponding radiation V points are generically critical Morse points with $s = 2$ [49], which would inevitably lead to a generic quadratic scaling for $1/Q_{\text{rad}}$ around such BICs.

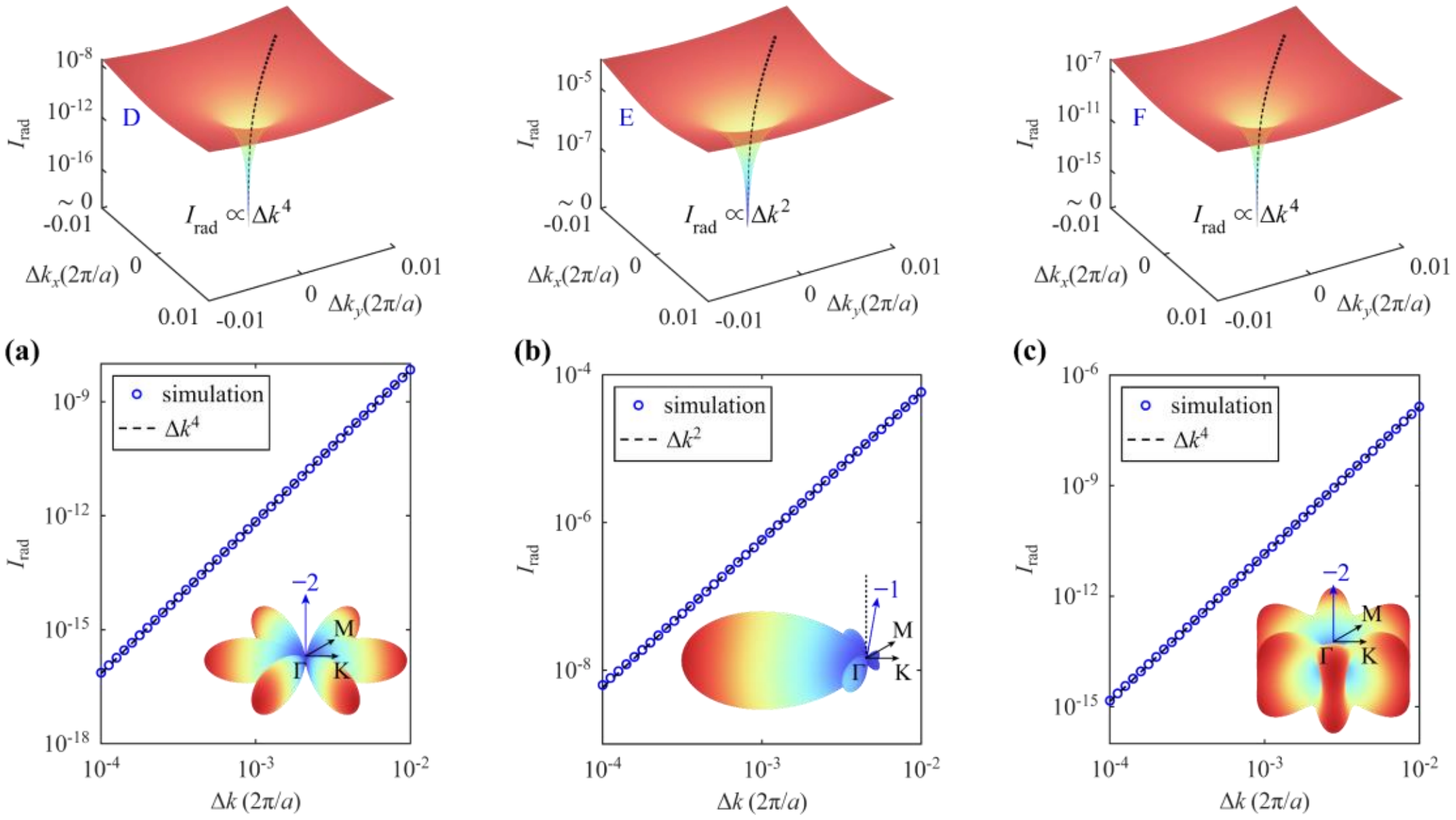

**FIG. 5.** Asymptotic analysis based on unit-cell radiations for hexagonal-lattice modes (a) D, (b) E, and (c) F. Upper panels show the normalized $I_{rad}$ distributions around the projected V points as functions of $\Delta k_x$ and $\Delta k_y$. Lower panels show the corresponding details on selected cross-sectional planes: blue open circles are numerical results, and black dashed lines are quartic, quadratic, and quartic references, respectively. Insets of the lower panels show the full unit-cell radiations, with the corresponding V points and their Poincaré indices specified; for E, the arrow marks the oblique direction of the V point (polar angle is 8.11°), and the vertical dotted line denotes the slab normal. The intensity normalization follows that in Fig. 1. For D and F, $s = 4$ is obtained, whereas $s = 2$ is obtained for E, consistent with the asymptotic behavior independently calculated from the complex eigenfrequencies of Bloch modes in Figs. 4(b)–4(d).

## Conclusions

In summary, we have shown that the unit-cell radiation distributions (in terms of both polarization and intensity) around the V point encode not only the topological charge of the BIC but also the $Q$-factor asymptotics of neighboring Bloch modes. We have revealed the unit-cell radiation intensities around its V point and $Q$-factors of Bloch modes around the BIC manifest the same asymptotic scaling law and further verify such correspondence in both square- and hexagonal-lattice photonic crystal slabs. This uncovered hidden connection can be exploited to rapidly screen candidate structures for a BIC of prescribed asymptotics, without the need to compute a dense sequence of neighboring Bloch modes. Our work provides a more efficient technique for asymptotic analysis of BICs, which might benefit BIC related fundamental explorations and practical applications such as BIC-based lasing, sensing and detections.

## Acknowledgments

This research was funded by the National Natural Science Foundation of China (Grants No. 12274462) and Hunan Province (Grants No. 2024JJ2056). J.H. and W.L. acknowledges useful discussions with Dr. Ming Lv and Dr. Zengping Su.

## Data availability

The data that support the findings of this article are openly available from the corresponding authors upon request.

## References

[1] C. W. Hsu, B. Zhen, J. Lee, S.-L. Chua, S. G. Johnson, J. D. Joannopoulos, and M. Soljačić, Observation of trapped light within the radiation continuum, Nature **499**, 188 (2013).

[2] C. W. Hsu, B. Zhen, A. D. Stone, J. D. Joannopoulos, and M. Soljačić, Bound states in the continuum, Nat. Rev. Mater. **1**, 16048 (2016).

[3] Y. Yang, C. Peng, Y. Liang, Z. Li, and S. Noda, Analytical perspective for bound states in the continuum in photonic crystal slabs, Phys. Rev. Lett. **113**, 037401 (2014).

[4] M. Kang, T. Liu, C. T. Chan, and M. Xiao, Applications of bound states in the continuum in photonics, Nat. Rev. Phys. **5**, 659 (2023).

[5] K. Koshelev, S. Lepeshov, M. Liu, A. Bogdanov, and Y. Kivshar, Asymmetric metasurfaces with high-$Q$ resonances governed by bound states in the continuum, Phys. Rev. Lett. **121**, 193903 (2018).

[6] X. Yin, P. Li, Z. Zhang, T. Inoue, C. Peng, and S. Noda, Light confinement in photonic crystal slabs: From wave optics to topology, Photonics Insights **4**, R13 (2025).

[7] A. Kodigala, T. Lepetit, Q. Gu, B. Bahari, Y. Fainman, and B. Kanté, Lasing action from photonic bound states in continuum, Nature **541**, 196 (2017).

[8] S. T. Ha, Y. H. Fu, N. K. Emani, Z. Pan, R. M. Bakker, R. Paniagua-Domínguez, and A. I. Kuznetsov, Directional lasing in resonant semiconductor nanoantenna arrays, Nat. Nanotechnol. **13**, 1042 (2018).

[9] M.-S. Hwang, H.-C. Lee, K.-H. Kim, K.-Y. Jeong, S.-H. Kwon, K. Koshelev, Y. Kivshar, and H.-G. Park, Ultralow-threshold laser using super-bound states in the continuum, Nat. Commun. **12**, 4135 (2021).

[10] M. Minkov, D. Gerace, and S. Fan, Doubly resonant $\chi^{(2)}$ nonlinear photonic crystal cavity based on a bound state in the continuum, Optica **6**, 1039 (2019).

[11] J. Wang, M. Clementi, M. Minkov, A. Barone, J.-F. Carlin, N. Grandjean, D. Gerace, S. Fan, M. Galli, and R. Houdré, Doubly resonant second-harmonic generation of a vortex beam from a bound state in the continuum, Optica **7**, 1126 (2020).

[12] L. Carletti, S. S. Kruk, A. A. Bogdanov, C. De Angelis, and Y. Kivshar, High-harmonic generation at the nanoscale boosted by bound states in the continuum, Phys. Rev. Research **1**, 023016 (2019).

[13] G. Zograf, K. Koshelev, A. Zalogina, V. Korolev, R. Hollinger, D.-Y. Choi, M. Zuerch, C. Spielmann, B. Luther-Davies, D. Kartashov, S. V. Makarov, S. S. Kruk, and Y. Kivshar, High-harmonic generation from resonant dielectric metasurfaces empowered by bound states in the continuum, ACS Photonics **9**, 567 (2022).

[14] V. Ardizzone, F. Riminucci, S. Zanotti, A. Gianfrate, M. Efthymiou-Tsironi, D. G. Suárez-Forero, F. Todisco, M. De Giorgi, D. Trypogeorgos, G. Gigli, K. Baldwin, L. Pfeiffer, D. Ballarini, H. S. Nguyen, D. Gerace, and D. Sanvitto, Polariton Bose–Einstein condensate from a bound state in the continuum, Nature **605**, 447 (2022).

[15] B. Zhen, C. W. Hsu, L. Lu, A. D. Stone, and M. Soljačić, Topological nature of optical bound states in the continuum, Phys. Rev. Lett. **113**, 257401 (2014).

[16] W. Chen, Y. Chen, and W. Liu, Singularities and Poincaré indices of electromagnetic multipoles, Phys. Rev. Lett. **122**, 153907 (2019).

[17] H. Qin, S. Chen, W. Zhang, H. Zhang, R. Pan, J. Li, L. Shi, J. Zi, and X. Zhang, Optical moiré bound states in the continuum, Nat. Commun. **15**, 9080 (2024).

[18] J. Li, H. Qin, W. Lv, Y. Shi, B. Li, and Q. Song, Observation of anomalous charge-free bound states in the continuum, Phys. Rev. Lett. **137**, 096202 (2026).

[19] W.-J. Zhang, Z.-P. Zhuang, X.-D. Chen, and J.-W. Dong, Bound states in the continuum with vectorial topological charge, Phys. Rev. Lett. **137**, 113803 (2026).

[20] L. Zhang, R. Zheng, S. You, L. Wang, W. Zhang, Y. Cai, M. Qu, J. Zhang, J. Chu, and L. Huang, Tailoring bound states in the continuum in photonic crystal slabs via lattice engineering, Phys. Rev. B **114**, 165425 (2026).

[21] Z. Fu, Y. Chen, F. Shi, R. Jin, J. Guo, Y. Zhang, F. Yu, J. Chen, L. Huang, C. Zhou, X. Chen, W. Lu, A. Alù, G. Li, and C.-W. Qiu, High-order photonic degeneracy enables topological reconfiguration in bound states in the continuum, Nat. Commun. **17**, 9203 (2026).

[22] M. Kang, M. Xiao, and C. T. Chan, Janus bound states in the continuum with asymmetric topological charges, Phys. Rev. Lett. **134**, 013805 (2025).

[23] C. Huang, C. Zhang, S. Xiao, Y. Wang, Y. Fan, Y. Liu, N. Zhang, G. Qu, H. Ji, J. Han, L. Ge, Y. Kivshar, and Q. Song, Ultrafast control of vortex microlasers, Science **367**, 1018 (2020).

[24] B. Wang, W. Liu, M. Zhao, J. Wang, Y. Zhang, A. Chen, F. Guan, X. Liu, L. Shi, and J. Zi, Generating optical vortex beams by momentum-space polarization vortices centred at bound states in the continuum, Nat. Photonics **14**, 623 (2020).

[25] T. Zhang, K. Dong, J. Li, F. Meng, J. Li, S. Munagavalasa, C. P. Grigoropoulos, J. Wu, and J. Yao, Twisted moiré photonic crystal enabled optical vortex generation through bound states in the continuum, Nat. Commun. **14**, 6014 (2023).

[26] J. Wang, X. Wang, Z. Wu, X. Zhao, S. Wu, L. Shi, Y. Kivshar, and J. Zi, Inherent spin-orbit locking in topological lasing via bound state in the continuum, Phys. Rev. Lett. **134**, 133802 (2025).

[27] Y. Chen, H. Deng, X. Sha, W. Chen, R. Wang, Y.-H. Chen, D. Wu, J. Chu, Y. S. Kivshar, S. Xiao, and C.-W. Qiu, Observation of intrinsic chiral bound states in the continuum, Nature **613**, 474 (2023).

[28] X. Yin, J. Jin, M. Soljačić, C. Peng, and B. Zhen, Observation of topologically enabled unidirectional guided resonances, Nature **580**, 467 (2020).

[29] H. Qin, Z. Su, M. Liu, Y. Zeng, M.-C. Tang, M. Li, Y. Shi, W. Huang, C.-W. Qiu, and Q. Song, Arbitrarily polarized bound states in the continuum with twisted photonic crystal slabs, Light Sci. Appl. **12**, 66 (2023).

[30] J. Jin, X. Yin, L. Ni, M. Soljačić, B. Zhen, and C. Peng, Topologically enabled ultrahigh-$Q$ guided resonances robust to out-of-plane scattering, Nature **574**, 501 (2019).

[31] M. Kang, S. Zhang, M. Xiao, and H. Xu, Merging bound states in the continuum at off-high symmetry points, Phys. Rev. Lett. **126**, 117402 (2021).

[32] M. Kang, L. Mao, S. Zhang, M. Xiao, H. Xu, and C. T. Chan, Merging bound states in the continuum by harnessing higher-order topological charges, Light Sci. Appl. **11**, 228 (2022).

[33] G. Sun, Y. Wang, Y. Li, Z. Cui, W. Chen, and K. Zhang, Tailoring topological nature of merging bound states in the continuum by manipulating structure symmetry of the all-dielectric metasurface, Phys. Rev. B **109**, 035406 (2024).

[34] K. Peng, J. Moon, Y. Meng, K. Goudarzi, W. Li, Q. Gu and W. Bao, Robust single-mode laser via merging bound state in the continuum, Light Sci. Appl.**15**, 255 (2026).

[35] H. Qin, W. Zhang, S. Chen, H. Zhang, R. Pan, J. Li, L. Shi, J. Zi, and X. Zhang, Quasi-bound flat bands in the continuum, Nat. Commun. **16**, 10835 (2025).

[36] N. D. Le, P. Bouteyre, A. Kheir-Aldine, F. Dubois, S. Cueff, L. Berguiga, X. Letartre, P. Viktorovitch, T. Benyattou, and H. S. Nguyen, Super bound states in the continuum on a photonic flatband: Concept, experimental realization, and optical trapping demonstration, Phys. Rev. Lett. **132**, 173802 (2024).

[37] M. Zhou, A. R. K. Kalapala, M. Pan, R. Gibson, K. J. Reilly, T. Rotter, G. Balakrishnan, R. Bedford, W. Zhou, and S. Fan, Increasing the $Q$-contrast in large photonic crystal slab resonators using bound-states-in-continuum, ACS Photonics **10**, 1519 (2023).

[38] M. Zhou, M. Pan, C. Gautam, S. Seth, T. Rotter, G. Balakrishnan, W. Zhou, and S. Fan, General photonic-crystal slab cavity design for scalable high-power single-mode lasing, Light Sci. Appl. **15**, 353 (2026).

[39] Z. Zhang, S. Wang, C. Xu, Z. Chen, X. Huang, Y. Li, W. Zhou, X. Liu, Z. Han, Y. Xu, Y. Song, and X. Li, Single-mode directional metasurface lasing by folded-band truncation, Nat. Nanotechnol. (2026), https://doi.org/10.1038/s41565-026-02342-7.

[40] L. Yuan and Y. Y. Lu, Bound states in the continuum on periodic structures surrounded by strong resonances, Phys. Rev. A **97**, 043828 (2018).

[41] L. Yuan and Y. Y. Lu, Perturbation theories for symmetry-protected bound states in the continuum on two-dimensional periodic structures, Phys. Rev. A **101**, 043827 (2020).

[42] N. Zhang and Y. Y. Lu, Perturbation theory for resonant states near a bound state in the continuum, Phys. Rev. Lett. **134**, 013803 (2025).

[43] Y. Zhang, A. Chen, W. Liu, C. W. Hsu, B. Wang, F. Guan, X. Liu, L. Shi, L. Lu, and J. Zi, Observation of polarization vortices in momentum space, Phys. Rev. Lett. **120**, 186103 (2018).

[44] Q. Jiang, P. Hu, J. Wang, D. Han, and J. Zi, General bound states in the continuum in momentum space, Phys. Rev. Lett. **131**, 013801 (2023).

[45] H. M. Doeleman, F. Monticone, W. den Hollander, A. Alù, and A. F. Koenderink, Experimental observation of a polarization vortex at an optical bound state in the continuum, Nat. Photonics **12**, 397 (2018).

[46] T. Yoda and M. Notomi, Generation and annihilation of topologically protected bound states in the continuum and circularly polarized states by symmetry breaking, Phys. Rev. Lett. **125**, 053902 (2020).

[47] W. Liu and A. E. Miroshnichenko, Beam steering with dielectric metalattices, ACS Photonics **5**, 1733 (2018).

[48] T. Needham, Visual Differential Geometry and Forms: A Mathematical Drama in Five Acts (Princeton University Press, Princeton, NJ, 2021).

[49] Y. Matsumoto, An Introduction to Morse Theory (American Mathematical Society, Providence, RI, 2002).

[50] W. Liu and Y. S. Kivshar, Generalized Kerker effects in nanophotonics and meta-optics, Opt. Express **26**, 13085 (2018).

[51] Z. Sadrieva, K. Frizyuk, M. Petrov, Y. Kivshar, and A. Bogdanov, Multipolar origin of bound states in the continuum, Phys. Rev. B **100**, 115303 (2019).

[52] S. Gladyshev, A. Shalev, K. Frizyuk, K. Ladutenko, and A. Bogdanov, Bound states in the continuum in multipolar lattices, Phys. Rev. B **105**, L241301 (2022).

[53] N. Ustimenko, I. Fernandez-Corbaton, and C. Rockstuhl, Singular value decomposition to describe bound states in the continuum in periodic metasurfaces, Phys. Rev. B **113**, 235418 (2026).